\documentclass{aa}

\usepackage{graphicx}
\usepackage{txfonts}
\usepackage{amsmath}
\usepackage{subcaption}
\usepackage{placeins}
\usepackage[colorlinks=true, allcolors=blue]{hyperref}

\newcommand{\PLUTO}{\texttt{PLUTO}}

\graphicspath{{figures/}}

\begin{document}

   \title{Magnetic field deformation and seismology of coronal rain in 2.5D MHD simulations of coronal arcades}
   \titlerunning{Field deformation and seismology of coronal rain}

   \author{G. Sano\inst{1,2}\corrauth{gabriele.sano@unical.it}
        \and G. Cozzo\inst{4,3}\email{[[email]]}
        \and P. Pagano\inst{2,3}\email{[[email]]}
        \and A. Petralia\inst{3}\email{[[email]]}
        \and F. Reale\inst{2,3}\email{[[email]]}
}
   \authorrunning{G. Sano et al.}

   \institute{Dipartimento di Fisica, Universit\`a della Calabria,
              I-87036 Rende (CS), Italy
        \and Dipartimento di Fisica \& Chimica, Universit\`a di Palermo,
             Piazza del Parlamento 1, I-90134 Palermo, Italy
        \and INAF -- Osservatorio Astronomico di Palermo, Piazza del
             Parlamento 1, I-90134 Palermo, Italy
        \and Center for Astrophysics \textbar\ Harvard \& Smithsonian,
             60 Garden Street, Cambridge, MA 02138, USA
        }

  \abstract
   {Coronal rain forms by thermal instability in coronal loops subject to footpoint-concentrated heating. How the weight of the resulting condensations deforms the confining magnetic field, and how this feedback shapes their dynamics, remains poorly constrained.}
   {We investigate the dynamical coupling between coronal rain condensations and the magnetic field in a curved arcade, focusing on field-line deformation, fall velocities, and the oscillatory response of the loaded field.}
   {We perform magnetohydrodynamic simulations with the \PLUTO{} code, including field-aligned thermal conduction, optically thin radiative losses, and the Lionello--Linker--Miki\'c transition-region method. A hierarchy of models (1D, 2D, and 2.5D arcade with stochastic nanoflare heating) is used; the 2.5D simulation is analysed for field-line geometry, force budget, and oscillation spectra.}
   {Condensations form through the Thermal Non-Equilibrium cycle and bend the field lines into magnetic dips. The enhanced magnetic pressure gradient and tension partly support the plasma, yielding sub-ballistic fall velocities ($\sim 30$--$60\%$ of free fall). The blobs excite local kink-mode oscillations ($P\approx 365$~s); the seismologically inferred mode length ($L_{\rm eff}\approx 5.2$~Mm) matches the measured dip curvature radius ($R_c\approx 5.0$~Mm).}
   {The magnetic field is an active structural element in the transverse dynamics of coronal rain: dip formation provides a self-regulating mechanism for the observed sub-ballistic fall and supports magnetoseismological diagnostics of the local field.}


   \maketitle
   \nolinenumbers

\section{Introduction}
\label{sec:intro}
Coronal rain consists of cool, dense plasma condensations that form within the million-degree corona and fall back towards the chromosphere along magnetic field lines of closed coronal structures (loops) \citep{Kawaguchi1970, Antolin2020}. With temperatures of $\sim\!10^4$~K and number densities of $10^{10}$--$10^{11}$~cm$^{-3}$, embedded in a corona two orders of magnitude hotter and more tenuous, the condensations appear in chromospheric lines and cool EUV channels as clumpy, recurrent ``showers'' \citep{AntolinRouppe2012, Antolin2015}. Coronal rain has also become a sensitive diagnostic of the coronal heating function, because its very existence requires that heating be concentrated near the loop footpoints \citep{Antiochos1991, Antolin2010}.

The accepted formation mechanism is thermal instability \citep{Parker1953, Field1965} operating within the thermal non-equilibrium (TNE) cycle. According to loop modelling, when the heating is quasi-steady and sufficiently concentrated at the loop footpoints, no static equilibrium exists \citep{Antiochos1991}: dense plasma from the chromosphere fills the loop, the rising density enhances the optically thin radiative losses ($\propto n^2$), and once these exceed the locally available heating the apex cools catastrophically and condenses, only for the loop to drain and the cycle to restart \citep{Mikic2013, Froment2018, Klimchuk2019}. The cycle has been reproduced extensively, from one-dimensional hydrodynamic loop models \citep{Antiochos1999, Muller2003, Muller2005} to multidimensional MHD simulations \citep{Fang2013, Fang2015, Xia2017, Moschou2015, Li2022}, which recover the observed periodicities, condensation statistics, and limit-cycle behaviour.

A long-standing observational puzzle concerns the kinematics of the falling condensations. Measured velocities, in the range $30$--$150$~km~s$^{-1}$ with a mean near $70$~km~s$^{-1}$, are predominantly sub-ballistic: substantially smaller than the free-fall speed along the loop, with accelerations below the effective gravity \citep{Schrijver2001, AntolinRouppe2012}. Supersonic downflows approaching or even exceeding free fall are, however, occasionally reported in sunspot loops \citep{Kleint2014}. The gas-pressure gradient that builds up ahead of a descending blob provides part of the braking \citep{Muller2003, Antolin2010}, but the role played by the magnetic field itself remains incompletely characterised. In ideal MHD the plasma is frozen to the field \citep{Priest2014}, so the weight of a forming condensation acts on the field--plasma system as a whole. Whether, and how strongly, this weight deforms the field, and whether the resulting magnetic stresses feed back on the descent, is a question that one-dimensional models cannot address by construction, since they treat the field as a rigid, prescribed guide.

Multidimensional simulations have shown that condensations can locally distort the field \citep{Fang2015, Xia2017}, and the formation of magnetic dips is central to filament and prominence models \citep{LunaKarpen2012}. The transverse displacement of mass-loaded field lines also connects to coronal seismology \citep{Roberts1984, Edwin1983}: if a condensation oscillates within a self-generated dip, its period depends on the local Alfv\'en speed and density contrast, quantities that are otherwise difficult to measure. Achieving this diagnostic, however, requires gravity and the field to be misaligned, so that the condensation weight can bend the field lines transversely; line bending cannot be described instead in models with rectilinear flux-tube geometries, with gravity projected strictly along the field.
Some steps towards such a diagnostic have already been taken for the case of counter-propagating flows colliding along a coronal loop, where the impact generates transverse MHD waves in situ \citep{Antolin2018, Pagano2019}.

In this work we study coronal rain in a 2.5D MHD simulation where we consider a full magnetic arcade, gravity properly acts vertically across curved field lines and the field is free to respond dynamically to the condensation weight. Stochastic nanoflare heating drives the TNE cycle with realistic variability in the condensation sites and masses. We focus on three coupled questions: how the field deforms under the weight of the condensations, how this deformation regulates their fall, and what the resulting oscillations reveal about the local field through seismological inversion. Section~\ref{sec:model} describes the numerical model and the arcade setup. Section~\ref{sec:results} reports on the results of the simulation, including the TNE cycle and the condensation properties (Sect.~\ref{sec:tne}), the field-line deformation, the perpendicular force balance, and the sub-ballistic fall (Sect.~\ref{sec:dynamics}), the kink-mode interpretation of the condensation oscillations and the associated seismological inversion (Sect.~\ref{sec:seismology}). In Section~\ref{sec:discussion} we discuss the physical implications and the limitations of the model, and in Section~\ref{sec:conclusions} we summarise our conclusions.

\section{Numerical model and setup}
\label{sec:model}

To follow the formation of coronal rain and the deformation it induces in the magnetic field that guides it, we simulate a magnetic arcade in a two-dimensional Cartesian domain retaining all three vector components (a 2.5D configuration). The arcade is first relaxed to a force-balanced state; coronal rain is then triggered by a storm of stochastic heating events concentrated at the footpoints of a selected flux tube, which drives chromospheric evaporation and, in turn, condensation in the corona. We describe below the equations solved and the code used (Sect.~\ref{sec:equations}), the radiative losses and the transition-region treatment (Sect.~\ref{sec:microphysics}), the heating model (Sect.~\ref{sec:heating}), and the arcade setup with its boundary conditions (Sect.~\ref{sec:setup}).

\subsection{MHD equations and the PLUTO code}
\label{sec:equations}
We solve the time-dependent, single-fluid MHD equations with the \PLUTO{} code \citep{Mignone2007, Mignone2012}, a finite-volume, Godunov-type code for astrophysical plasmas. The system, written in conservative form, comprises the continuity, momentum, induction, and energy equations:
\begin{align}
   &\frac{\partial \rho}{\partial t} + \nabla\!\cdot(\rho\mathbf{v}) = 0,
   \label{eq:cont}\\[0.15cm]
   &\frac{\partial (\rho\mathbf{v})}{\partial t}
     + \nabla\!\cdot\!\left(\rho\mathbf{v}\mathbf{v}
       + \mathbf{I}\,P_\star - \frac{\mathbf{B}\mathbf{B}}{4\pi}\right)
     = \rho\mathbf{g},
   \label{eq:mom}\\[0.15cm]
   &\frac{\partial \mathbf{B}}{\partial t}
     - \nabla\!\times(\mathbf{v}\times\mathbf{B}) = 0,
   \label{eq:ind}\\[0.15cm]
   &\frac{\partial E}{\partial t}
     + \nabla\!\cdot\!\left[(E+P_\star)\mathbf{v}
       - \frac{(\mathbf{v}\cdot\mathbf{B})\mathbf{B}}{4\pi}\right]
     \nonumber\\
   &\qquad = \rho\mathbf{g}\cdot\mathbf{v}
       - \nabla\!\cdot\mathbf{F}_c - n_Hn_e\Lambda(T) + H.
   \label{eq:ene}
\end{align}
where $\rho$ is the mass density, $\mathbf{v}$ the plasma velocity, $\mathbf{B}$ the magnetic field, $\mathbf{g}$ the gravitational acceleration, and $\mathbf{I}$ the identity tensor; $P$ is the gas pressure, $P_\star = P + B^2/8\pi$ the total (gas plus magnetic) pressure, and $E$ the total energy density (internal, kinetic, and magnetic). The source terms on the right-hand side of Eq.~\eqref{eq:ene} are the divergence of the conductive flux $\mathbf{F}_c$ (Eq.~\ref{eq:cond}), the optically thin radiative losses $n_Hn_e\Lambda(T)$, where $n_H$ and $n_e$ are the hydrogen and electron number densities, $T$ the temperature, and $\Lambda(T)$ the radiative losses function (Sect.~\ref{sec:microphysics}), and the heating rate $H$ (Sect.~\ref{sec:heating}). The system is closed by the ideal-gas law $P = (2k_B/\mu m_H)\,\rho T$ for a fully ionised plasma, with $k_B$ the Boltzmann constant, $m_H$ the hydrogen mass, $\mu = 1.265$ the mean atomic mass for solar coronal abundances, and $\gamma = 5/3$ the adiabatic index. Intercell fluxes are computed with an HLL Riemann solver and second-order reconstruction; the solenoidal constraint $\nabla\!\cdot\mathbf{B}=0$ is enforced within \PLUTO{}'s constrained-transport framework. In the 2.5D arcade (Sect.~\ref{sec:setup}) gravity is the full solar value $\mathbf{g} = -g_\odot\hat{\mathbf{z}}$, acting vertically and therefore in general at an angle to $\mathbf{B}$; this misalignment is what permits the transverse field-line deformation studied here.

Thermal conduction is anisotropic, with the flux limited between the classical Spitzer value and the saturated flux $F_\mathrm{sat}=5\phi\rho c_\mathrm{iso}^3$ \citep{CowieMcKee1977},
\begin{equation}
   \mathbf{F}_c = \frac{F_\mathrm{sat}}{F_\mathrm{sat}+|\mathbf{F}_\mathrm{cl}|}
                  \,\mathbf{F}_\mathrm{cl},\qquad
   \mathbf{F}_\mathrm{cl} = \kappa_\parallel\hat{\mathbf{b}}
                            (\hat{\mathbf{b}}\cdot\nabla T)
                            + \kappa_\perp\nabla_\perp T,
   \label{eq:cond}
\end{equation}
where $\mathbf{F}_\mathrm{cl}$ is the classical Spitzer flux, $\hat{\mathbf{b}}=\mathbf{B}/|\mathbf{B}|$ the unit vector along the field, and $\nabla_\perp T$ the temperature gradient perpendicular to it; $\kappa_\parallel = K_\parallel T^{5/2}$ (with $K_\parallel = 9.2\times10^{-7}$ in cgs) and $\kappa_\perp$ are the Spitzer--H\"arm conduction coefficients along and across $\mathbf{B}$ \citep{SpitzerHarm1953}, the latter strongly suppressed in the magnetised corona. In $F_\mathrm{sat}$, $c_\mathrm{iso}$ is the isothermal sound speed and $\phi=0.9$ a dimensionless free parameter. The conduction operator is advanced with super-time-stepping \citep{Alexiades1996} to relax the otherwise prohibitive explicit parabolic time-step.

\subsection{Radiative losses and transition-region treatment}
\label{sec:microphysics}
Radiative cooling is treated as optically thin, $Q_\mathrm{rad}=n_Hn_e\Lambda(T)$, with the loss function $\Lambda(T)$ computed from the CHIANTI~v.7 atomic database \citep{Dere1997, Landi2012} for coronal abundances \citep{WidingFeldman1992}, as in \citet{RealeLandi2012}, and applied in a fractional-step formalism that preserves second-order time accuracy.

Resolving the transition region (TR) is the central numerical difficulty of loop simulations: temperature and density change by two orders of magnitude over $\lesssim\!100$~km, with a temperature scale length that can fall below 1~km during impulsive events. An under-resolved TR using standard Spitzer conduction artificially reduces chromospheric evaporation and, therefore, coronal densities  \citep{BradshawCargill2013}, biasing any density-squared diagnostic. We thus adopt the Lionello--Linker--Miki\'c (LLM) treatment \citep{Lionello2009, Mikic2013}: below a cutoff temperature $T_c$ the parallel conductivity is artificially enhanced and the radiative loss rate correspondingly reduced, while the product $\Lambda\,\kappa_\parallel$ is held fixed so that the TR is broadened to the grid scale without altering the energy radiated or conducted through it, integrated across the layer. We use $T_c = 2.5\times10^5$~K. This allows the coronal response to be captured at moderate resolution; we return to the implications for the condensation scale in Sect.~\ref{sec:caveats}.

\subsection{Heating: background and stochastic nanoflares}
\label{sec:heating}
The heating is split as $H = H_\mathrm{bg} + H_\mathrm{loc}$. The spatially uniform background $H_\mathrm{bg}$ sustains the initial atmosphere against radiative and conductive losses and is calibrated through the RTV scaling laws \citep{Rosner1978, Serio1981}; for the arcade we use $H_\mathrm{bg}=4.2\times10^{-5}$~erg\,cm$^{-3}$\,s$^{-1}$, maintaining a $\sim\!0.8$~MK static corona.

\begin{figure}
   \centering
   \includegraphics[width=\columnwidth]{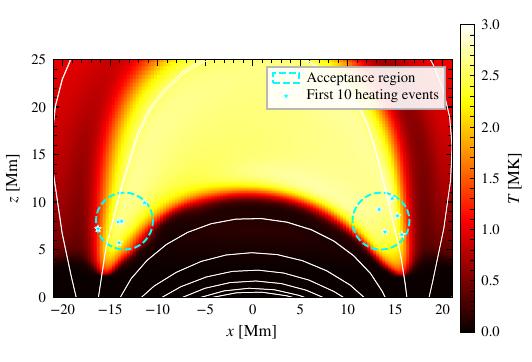}
   \caption{Nanoflare heating configuration, on the temperature map at $t=6960$~s. Dashed circles mark the footpoint acceptance regions ($r_\mathrm{accept}\approx3$~Mm); symbols mark the locations of the first ten heating events. White curves are representative field lines of the enhanced flux tube. The temporal evolution of the temperature over the whole storm ($t=0$--27\,840~s), with each heating event marked as it occurs and colour-coded by its energy, is available as an online movie (fig1\_movie.mp4).}
   \label{fig:nanoflare}
\end{figure}

The localised component $H_\mathrm{loc}$ drives the TNE cycle and is implemented as a stochastic ``nanoflare storm'' that mimics the intermittent, footpoint-rooted energy release expected from photospheric driving \citep{Parker1988, Klimchuk2006}. Each event $k$ contributes a heating rate $H_k$ with a Gaussian profile in the simulation plane and in time, centred at the in-plane position $\mathbf{x}_k$ and time $t_k$,
\begin{equation}
   H_k(\mathbf{x},t) = H_{0,k}\,
     \exp\!\left(-\frac{|\mathbf{x}-\mathbf{x}_k|^2}{2\sigma_x^2}\right)
     \exp\!\left(-\frac{(t-t_k)^2}{2\sigma_t^2}\right),
   \label{eq:nanoflare}
\end{equation}
with spatial width $\sigma_x=3\times10^7$~cm and temporal width $\sigma_t=15$~s. Integrated over the plane, over time, and across the single-cell thickness of the invariant direction ($\Delta y\simeq\sigma_x$), each event releases an energy $E_k = (2\pi)^{3/2} H_{0,k}\,\sigma_x^2\,\Delta y\,\sigma_t \simeq (2\pi)^{3/2} H_{0,k}\,\sigma_x^3\,\sigma_t$, with $H_{0,k}$ its peak rate. The peak rates $H_{0,k}$ are drawn so that the event energies follow a power law $dN/dE \propto E^{-\alpha}$ with $\alpha = 1.9$ over a dynamic range $E_\mathrm{max}/E_\mathrm{min}\sim10^4$, close to, though slightly steeper than, the $\alpha\approx1.8$ inferred from flare statistics \citep{Dennis1985, Klimchuk2015}, and consistent with self-organised-criticality models of the coronal field \citep{LuHamilton1991}. 
Event times $t_k$ are drawn uniformly within the storm, and the storm repeats with period $T_\mathrm{period}\approx2780$~s: the same set of events is re-applied identically in each period, so that the total localised heating is
\begin{equation}
   H_\mathrm{loc}(\mathbf{x},t) = \sum_{k} H_k\big(\mathbf{x},\,t \bmod T_\mathrm{period}\big),
   \qquad 0<t_k<T_\mathrm{period},
   \label{eq:storm}
\end{equation}
with $H_k$ given by Eq.~\eqref{eq:nanoflare}. Event positions are confined by rejection sampling to circular acceptance regions of radius $r_\mathrm{accept}=3\times10^8$~cm at the two footpoints of the target flux tube (Fig.~\ref{fig:nanoflare}), keeping the heating concentrated at low altitude as required for TNE \citep{Antiochos1991, Klimchuk2019}.
The storm comprises $N=500$ events releasing $E_\mathrm{tot}\approx1.1\times10^{27}$~erg in each period, calibrated to reach apex temperatures of $\sim\!2.5$~MK during the evaporation phase. The effective heating scale, $\sigma_\mathrm{eff}\approx L/10$, places the loop in the strongly footpoint-concentrated regime required for TNE \citep{Mikic2013, Froment2018}; consistent with this, \citet{Testa2005} found that loops heated near the footpoints admit no static solution and instead settle into quasi-steady, pulse-heated states.

\subsection{The 2.5D magnetic arcade}
\label{sec:setup}
The simulation is performed in a Cartesian box $(x,z)$ with translational invariance along $y$ (a 2.5D configuration: two spatial dimensions, three vector components). The horizontal coordinate spans the arcade footpoints and the vertical coordinate runs from the chromosphere into the corona. The domain covers $|x|\le 4.2\times10^9$~cm and $-4.2\times10^8\le z\le 7.0\times10^9$~cm, discretised on a $256\times256$ grid that combines a finely, uniformly resolved chromosphere--corona interface with stretched zones in the upper corona, so that resolution is concentrated where the TR gradients are steepest. The initial atmosphere is a hydrostatic stratification \citep{Serio1981, Guarrasi2014}: a cool, dense chromosphere ($T\sim10^4$~K, $n\sim10^{13}$--$10^{14}$~cm$^{-3}$) acting as a mass reservoir, a thin TR, and a tenuous corona ($T_\mathrm{cor}=8\times10^5$~K) maintained by $H_\mathrm{bg}$. Key parameters are collected in Table~\ref{tab:params}.

\begin{figure}
   \centering
   \includegraphics[width=\columnwidth]{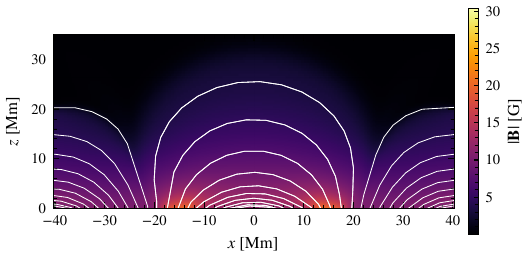}
   \caption{Initial magnetic-field configuration after relaxation: magnitude $|\mathbf{B}|$ (colour) with representative field lines (white). The Lorentzian enhancement appears as the localised intensification of the central flux tube, where $|\mathbf{B}|$ reaches $\sim\!30$~G at the footpoints; the periodic repetition at $|x|\gtrsim20$~Mm reflects the equatorial-symmetric boundaries.}
   \label{fig:setup}
\end{figure}

The initial field is a potential (current- and divergence-free) dipolar arcade,
\begin{equation}
   B_x = B_0\cos\!\Big(\frac{\pi x}{L_x}\Big)e^{-\pi z/L_x},\quad
   B_z = -B_0\sin\!\Big(\frac{\pi x}{L_x}\Big)e^{-\pi z/L_x},
   \label{eq:arcade}
\end{equation}
with $B_0=10$~G and $L_x$ the arcade half-width, so that the field decays with height to $\sim\!28\%$ of its footpoint value at the apex ($z\approx0.4\,L_x$). A target flux tube is singled out by enhancing pressure, density, and field by a factor $(1+5\mathcal{L})$ through a Lorentzian $\mathcal{L}(C)$ of the flux-surface label $C=\pi z/L_x-\ln|\cos(\pi x/L_x)|$, which is constant along unperturbed arcade field lines. This intensifies $|\mathbf{B}|$ to $\sim\!30$~G at the footpoints of the target tube (Fig.~\ref{fig:setup}) and keeps its plasma-$\beta$ low enough to retain structural integrity, while concentrating the nanoflare heating on a well-defined loop.

Boundary conditions follow standard practice for arcade simulations \citep{Fang2013, Li2022}. Equatorial-symmetric conditions at $x=\pm x_\mathrm{max}$ exploit the left--right symmetry of the potential field ($v_x$ and $B_x$ change sign; scalars are reflected). The lower boundary anchors the field in a replenished chromospheric reservoir by overwriting pressure and density with the hydrostatic stratification and reversing $v_z$, consistent with photospheric turnover times far exceeding the run duration. The upper boundary is reflective but lies at $z_\mathrm{max}=70$~Mm, well above the apex ($\sim\!25$--30~Mm), so that reflected perturbations are strongly damped before re-entering the closed field region. Each run begins with a relaxation phase under $H_\mathrm{bg}$ alone, so that the field settles into force balance with the plasma before the storm is switched on.

The same TNE mechanism and condensation properties were first reproduced, as a validation of the microphysics, in 1D hydrodynamic and 2D axisymmetric MHD models with a deterministic  heating function at the footpoints,
\begin{equation}
   H_\mathrm{loc} = H_0\,f(t)\,e^{-r^2/2\sigma_r^2}\sum_{\pm}\exp\!\left[-\frac{(s\mp s_0)^2}{2\sigma_s^2}\right],
   \label{eq:detheat}
\end{equation}
where $s$ is the coordinate along the loop in 1D and along the tube axis in 2D ($s=0$ at the apex), $s_0=2.1\times10^9$~cm, which places the two heating centroids $\approx\!3$~Mm above the chromosphere, $r$ is the distance from the tube axis (the factor in $r$ is absent in 1D), and $f(t)$ rises linearly from 0 to 1 over 150~s after the initial relaxation ($t=4176$~s) and is constant afterwards. We used $H_0=2.0\times10^{-2}$ and $5.6\times10^{-2}$~erg\,cm$^{-3}$\,s$^{-1}$ and $\sigma_s=3\times10^8$ and $1.5\times10^8$~cm in 1D and 2D, respectively, and $\sigma_r=3\times10^8$~cm. Here we report on the 2.5D arcade runs, in which the dynamical field--plasma coupling that is the subject of this paper first becomes accessible.

\begin{table}
   \caption{Main parameters of the 2.5D arcade simulation.}
   \label{tab:params}
   \centering
   \begin{tabular}{l l}
   \hline\hline
   Parameter & Value \\
   \hline
   Domain $(x,z)$        & $\pm42$~Mm $\times$ $[-4.2,\,70]$~Mm \\
   Grid $N_x\times N_z$  & $256\times256$ \\
   Chromosphere $T,\,n$  & $10^4$~K, $10^{13}$--$10^{14}$~cm$^{-3}$ \\
   Corona $T_\mathrm{cor}$ & $8\times10^5$~K \\
   Background heating $H_\mathrm{bg}$ & $4.2\times10^{-5}$~erg\,cm$^{-3}$\,s$^{-1}$ \\
   Arcade field $B_0$    & 10~G (enhanced tube $\sim$30~G) \\
   Nanoflares $N$, $E_\mathrm{tot}$ & 500, $1.1\times10^{27}$~erg \\
   Event $\sigma_x,\,\sigma_t$ & $3\times10^7$~cm, 15~s \\
   Power-law index $\alpha$ & 1.9 \\
   Acceptance radius $r_\mathrm{accept}$ & $3\times10^8$~cm \\
   Storm period $T_\mathrm{period}$ & 2780~s \\
   \hline
   \end{tabular}
\end{table}

\section{Results}
\label{sec:results}

The results presented below are based on a single 2.5D arcade run, followed for about $10.5$~h after relaxation, during which the loop completes three TNE cycles; we analyse in detail the two best-resolved condensations, which form in the first two cycles. The arcade reproduces the coronal rain phenomenology already established in one and two-dimensional models, but adds the degree of freedom those models lack: the magnetic field is free to move. The condensations form much as they do in one dimension, but their weight bends the field lines that carry them, and the resulting deformation both brakes their fall and supplies the restoring force for the transverse oscillations from which we infer the local field.

\subsection{Coronal rain formation: the TNE cycle}
\label{sec:tne}
\begin{figure*}
   \centering
   \includegraphics[width=\textwidth]{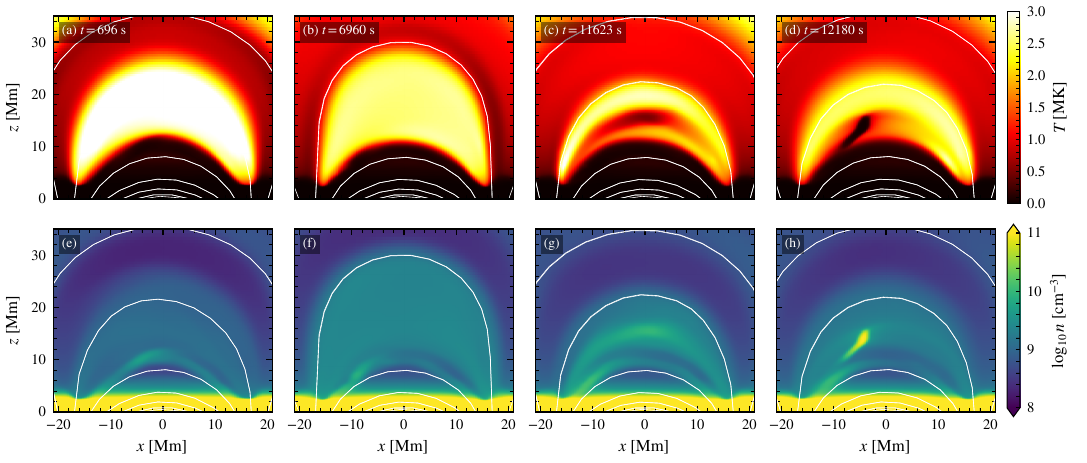}
   \caption{Temperature (top row, panels a--d) and number density (bottom row, panels e--h) during one TNE cycle in the arcade, at $t=696$, 6960, 11\,623, and 12\,180~s: chromospheric evaporation filling the loop, the hot ($\sim\!2.5$~MK) and denser coronal loop, the onset of thermal instability near the apex, where the plasma cools and its density rises, and the fully formed cold, dense condensation ($n\approx10^{11}$~cm$^{-3}$). White lines are magnetic field lines. The density scale saturates in the chromosphere ($n\sim10^{14}$~cm$^{-3}$). The evolution of density and temperature over the three TNE cycles of the run ($t=0$--41\,725~s) is available as an online movie (fig3\_movie.mp4).}
   \label{fig:tne}
\end{figure*}

After the relaxation phase ($\sim\!4000$~s), during which the field settles into force balance and the temperature of the arcade is around $0.8$~MK, the nanoflare storm drives the loop through the canonical TNE cycle (Fig.~\ref{fig:tne}). Impulsive footpoint heating raises the local chromospheric pressure and drives evaporative upflows that fill the tube; within a few thousand seconds the apex reaches $\sim\!2.5$~MK and the coronal density rises by more than an order of magnitude. As the density grows, the radiative losses ($\propto n^2$) overtake the heating conducted to the apex, the temperature declines, and cooling accelerates into a thermal runaway, as radiative losses become more efficient when the temperature drops below $\sim\!1$~MK.
The temperature collapses locally from coronal to chromospheric values in a few tens of seconds while the pressure deficit draws in surrounding plasma, raising the density by about two orders of magnitude in a spot. The resulting condensations have $T\sim10^4$~K and $n\sim10^{10}$--$10^{11}$~cm$^{-3}$, matching the observed range \citep{AntolinRouppe2012, Antolin2015}, with a sharp condensation--corona transition spanning only a few cells.

Two features distinguish the stochastically heated arcade from the symmetric lower-dimensional models. First, condensations do not form exclusively at the apex: their sites are set by the recent local history of heating events relative to the radiative losses, producing the spatial and temporal variability of formation seen in observations and in comparable simulations \citep{Li2022, Jercic2024}. Second, the cycle is only quasi-periodic. The storm repeats every $T_\mathrm{period}\approx2780$~s, but not every storm leads to a condensation, so the effective TNE period is several times longer; we measure it from the loop breathing (Sect.~\ref{sec:breathing}) as $\sim\!4$~h, within the $3$--$16$~h range of EUV pulsation events \citep{Auchere2016, Froment2017, Froment2018}. Aside from these differences, the cycle reproduces the phenomenology established in the 1D and 2D runs, confirming that the added geometric freedom does not alter the underlying thermodynamics.

To track condensations we flag dense and cold cells with $n>7\times10^9$~cm$^{-3}$ and $T<10^5$~K, but excluding any cell already below the temperature threshold at $t=0$, so that the pre-existing chromosphere is removed and only plasma that has cooled through the radiative runaway is retained; connected regions above a minimum area are then labelled and their mass, centre-of-mass position, and velocity followed in time. The resulting fall speeds are consistently sub-ballistic, within the observed $30$--$150$~km~s$^{-1}$ range \citep{AntolinRouppe2012}, whose origin we analyse next.

\subsection{Magnetic field deformation and blob dynamics}
\label{sec:dynamics}

Having established that the arcade produces coronal rain with the expected thermodynamic properties, we now ask how the magnetic field behaves while the condensations form and fall. We first show that the weight of a condensation bends the field lines into a local magnetic dip (Sect.~\ref{sec:dips}); we then analyse the force balance perpendicular to the field, which sets the depth of the dip and supports the condensation quasi-statically (Sect.~\ref{sec:perp}); and finally the force budget along the field, which accounts for the sub-ballistic fall (Sect.~\ref{sec:parallel}).

\subsubsection{Field-line deformation: magnetic dips}
\label{sec:dips}
\begin{figure*}
   \sidecaption
   \includegraphics[width=12cm]{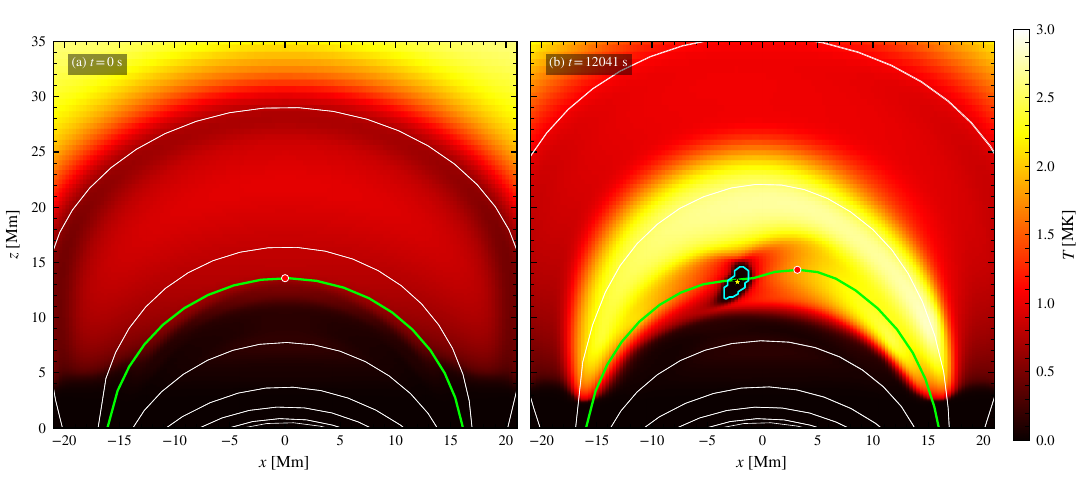}
   \caption{Field-line geometry before and after condensation. (a) Unperturbed configuration ($t=0$): the line (green) later threading the condensation has a smooth arch, apex at $z\approx14$~Mm (red dot). (b) Loaded configuration ($t=12\,041$~s): the same line, traced from the identical footpoint, is deflected downward beneath the blob (cyan contour); the centre of mass (yellow star) lies in the dip and the apex has shifted laterally. Backgrounds are temperature maps (0--3~MK).}
   \label{fig:dip}
\end{figure*}

As the plasma is frozen to the field, the weight of a forming condensation acts on the field--plasma system as a whole. In the arcade geometry, where gravity has a component transverse to $\mathbf{B}$, the condensation bends the loaded field lines downward into a local magnetic dip. Figure~\ref{fig:dip} contrasts the field line threading the centre of mass of the first condensation before formation (panel a) and shortly after ($t=12\,041$~s, panel b). The initially smooth arch develops a pronounced downward deflection localised at the blob, whose centre of mass sits within the dip, while the apex shifts laterally, reflecting the asymmetric mass loading. The deformation is largest high in the loop, where the field is weakest, and relaxes towards the unperturbed arcade near the footpoints, where flux conservation strengthens the field and stiffens it against bending.

\begin{figure}
   \centering
   \includegraphics[width=\columnwidth]{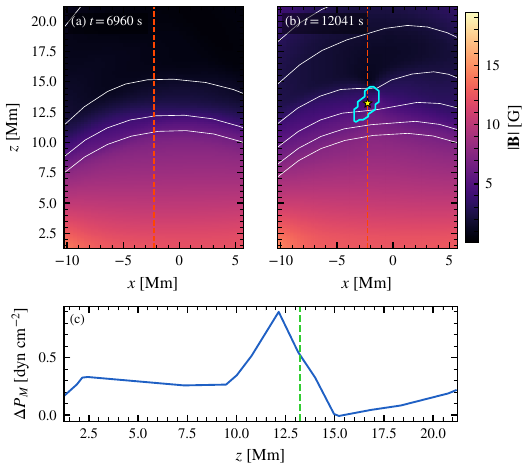}
   \caption{Zoom on the field around the condensation. (a) Reference ($t=6960$~s) and (b) loaded state ($t=12\,041$~s): field magnitude $|\mathbf{B}|$ (colour) and field lines (white); below the blob (cyan contour, centre of mass marked by the yellow star) the lines are compressed, above it rarefied. The dashed orange line marks the vertical cut through the centre of mass. (c) $\Delta P_M$ along that cut (dashed green: blob height): a global enhancement (flux-tube contraction) plus a localised peak below and deficit above the blob, the mechanical signature of the condensation weight.}
   \label{fig:fielddensity}
\end{figure}

The deformation is sharply localised. Comparing the loaded line with its unperturbed neighbours, the vertical displacement $\Delta z(x)$ is strongly peaked at the horizontal position of the blob and decays within a fraction of a Mm on either side. This localisation has two consequences, both visible in Fig.~\ref{fig:fielddensity}, which shows the field magnitude and field-line spacing around the blob before and after condensation. First, the field lines beneath the blob are compressed and those above rarefied, thus redistributing the magnetic pressure $P_M = B^2/8\pi$. Panel~(c) quantifies this through $\Delta P_M = [B^2(t_\mathrm{blob}) - B^2(t_\mathrm{ref})]/8\pi$ along the vertical cut through the centre of mass: a global positive offset of $\approx\!0.27$~dyn~cm$^{-2}$ (the contraction of the whole flux tube as the cooling plasma loses pressure and flux conservation raises $|\mathbf{B}|$) is overlaid by a localised peak just below the blob, where $\Delta P_M$ reaches $\approx\!0.9$~dyn~cm$^{-2}$, and by a sharp deficit just above it, where $\Delta P_M$ falls back to zero. The gradient of this sub-blob pressure enhancement provides an upward force that partially supports the condensation (Sect.~\ref{sec:perp}). Second, the strong differential displacement between the loaded line and its neighbours creates a localised magnetic shear that, as we show in Sect.~\ref{sec:seismology}, sets up the transverse restoring force for the observed oscillations.

\subsubsection{Perpendicular force balance and quasi-static support}
\label{sec:perp}
The physics of dip formation is clearest in the force balance perpendicular to $\mathbf{B}$. Decomposing the Lorentz force into tension and magnetic-pressure gradient, $\mathbf{F}_L = (B^2/4\pi)\,\boldsymbol{n} - \nabla_\perp(B^2/8\pi)$, where $\boldsymbol{n} = (\hat{\mathbf{b}}\cdot\nabla)\hat{\mathbf{b}}$ is the field-line curvature vector, of magnitude $1/R_c$ with $R_c$ the local curvature radius, the perpendicular equilibrium reads
\begin{equation}
   \nabla_\perp\!\left(P + \frac{B^2}{8\pi}\right)
     = \rho\, g_\perp + \frac{B^2}{4\pi}\,\boldsymbol{n}.
   \label{eq:perpbal}
\end{equation}
Here $g_\perp$ is the component of gravity perpendicular to $\mathbf{B}$, so that $\rho\,g_\perp$ is the perpendicular weight of the plasma. In the unperturbed arcade the curvature vector points towards the centre of curvature, i.e. downward, so magnetic tension acts in the same sense as the perpendicular gravity rather than opposing it. 
This is the opposite of the familiar straight-flux-tube picture: there a field line is straight until a transverse displacement bends it, and the tension that appears pulls it back, so tension confines. An arched line is already bent, and its tension pulls the plasma further down. The gradient of the total pressure, $\nabla_\perp(P + B^2/8\pi)$, is therefore the only term left to support any added weight.
In the tenuous corona a modest gradient suffices to satisfy Eq.~\eqref{eq:perpbal}. When a condensation forms, $\rho g_\perp$ rises by two orders of magnitude and breaks the balance; the line sags, increasing the curvature and compressing the field beneath the blob, until the enhanced $\nabla_\perp(B^2/8\pi)$ restores equilibrium. The dip is thus a new quasi-static balance in which the sub-blob magnetic-pressure gradient carries the condensation weight.

\begin{figure}
   \centering
   \includegraphics[width=\columnwidth]{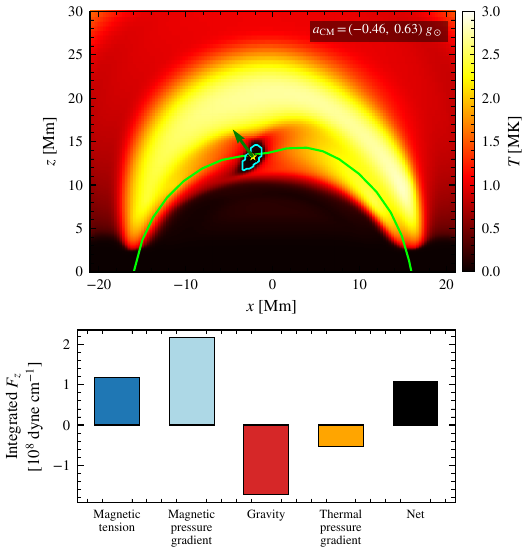}
   \caption{Vertical force balance at $t=12\,041$~s. Top: blob position (cyan contour), centre of mass (yellow star) and acceleration (arrow) on the temperature map. Bottom: vertical force components integrated over the blob (magnetic tension, magnetic-pressure gradient, gravity, and thermal-pressure gradient) together with the net force. The magnetic-pressure gradient dominates the upward support; the net force is slightly positive.}
   \label{fig:perp}
\end{figure}

Within the dip, by contrast, the field line acquires an inverse (concave-up) curvature, so the tension there reverses and points upward, reinforcing rather than opposing the support. Figure~\ref{fig:perp} shows the vertical force components integrated over the blob at $t=12\,041$~s: gravity (downward) is opposed chiefly by the magnetic-pressure gradient, with the tension adding a smaller upward contribution by virtue of the inverse curvature, while the thermal-pressure gradient is minor. The net vertical force is slightly positive, i.e. at this instant the magnetic restoring forces marginally exceed gravity and arrest the descent. This is the quantitative counterpart of the trapping seen in the kinematics (Sect.~\ref{sec:parallel}).

\subsubsection{Parallel force budget and sub-ballistic fall}
\label{sec:parallel}
\begin{figure}
   \centering
   \includegraphics[width=\columnwidth]{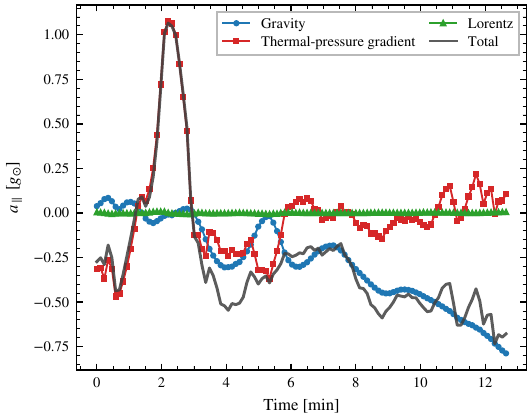}
   \caption{Field-aligned accelerations of the first blob, obtained by projecting each force on the local field direction $\hat{\mathbf{b}}$ in every cell and integrating over the condensation: gravity (blue), thermal-pressure gradient (red), Lorentz force (green), and their sum (grey). In the first $\sim\!6$~min the blob is trapped near the bottom of the dip, where $g_\parallel$ is small and changes sign; afterwards it slides along the loop leg under the projected gravity. 
   Since the Lorentz force is perpendicular to $\mathbf{B}$, its field-aligned term should vanish: it stays below $0.01\,g_\odot$ (median $|F_{L,\parallel}|/|F_{g,\parallel}|\approx0.5\%$), a residual due to the truncation error of the finite differences with which $\mathbf{F}_L$ is computed (Sect.~\ref{sec:parallel}).}
   \label{fig:parforce}
\end{figure}

We now follow two representative condensations through the first two TNE cycles (Table~\ref{tab:blobs}). Along the field, the centre-of-mass motion obeys
\begin{equation}
   \rho\,\frac{dv_\parallel}{dt} = -\frac{\partial P}{\partial s}
        + \rho\, g_\parallel,\qquad g_\parallel = g_\odot\,b_z,
   \label{eq:pareom}
\end{equation}
where $s$ is the arc length along the field, $v_\parallel$ the field-aligned (centre-of-mass) velocity, $g_\parallel$ the gravity component along the field, and $b_z = B_z/|\mathbf{B}|$ the vertical component of the unit field vector. 
No magnetic term appears in Eq.~\eqref{eq:pareom}, because the Lorentz force, $(\nabla\times\mathbf{B})\times\mathbf{B}/4\pi$, is perpendicular to $\mathbf{B}$; so are, by definition, its two components introduced in Sect.~\ref{sec:perp}, the magnetic tension $(B^2/4\pi)\,\boldsymbol{n}$ and the magnetic-pressure gradient $-\nabla_\perp(B^2/8\pi)$. The parallel dynamics are therefore purely hydrodynamic: a competition between projected gravity and the thermal-pressure gradient. The field nonetheless sets the geometry, through $b_z(s)$, along which that competition occurs. As a check of the force budget, we compute $\mathbf{F}_L=(\mathbf{B}\cdot\nabla)\mathbf{B}/4\pi-\nabla(B^2/8\pi)$ from the simulation output with second-order centred differences, project all forces on the local $\hat{\mathbf{b}}$ in each cell, and integrate over the condensation. The resulting field-aligned Lorentz term cancels to 0 with a median of $\approx\!0.5\%$ of the projected gravity for both blobs (Fig.~\ref{fig:parforce}), a residual set by the truncation error of the finite differences.

Figure~\ref{fig:parforce} shows the resulting field-aligned budget of the first blob, in which two phases can be distinguished. During the first $\sim\!6$~min the condensation is still forming and accreting near the bottom of the dip, where the field is nearly horizontal: the projected gravity remains small (between $-0.3$ and $+0.1\,g_\odot$) and changes sign as the centre of mass moves across the point where $b_z=0$, while the thermal-pressure gradient fluctuates strongly (between $\approx\!-0.5$ and $+1\,g_\odot$) as the surrounding plasma adjusts to the forming condensation. The net acceleration is small on average ($\approx\!-0.1\,g_\odot$), and the blob remains trapped in the dip. Afterwards the blob leaves the dip and slides along the loop leg: $|b_z|$ increases up to $\approx\!0.75$, the projected gravity grows to $\approx\!-0.8\,g_\odot$, and the pressure-gradient term settles within $\pm0.2\,g_\odot$, so that the descent is driven by gravity along the field. The Lorentz term cancels to 0 within a confidence of  $0.01\,g_\odot$ throughout.

\begin{figure*}
   \centering
   \includegraphics[width=\textwidth]{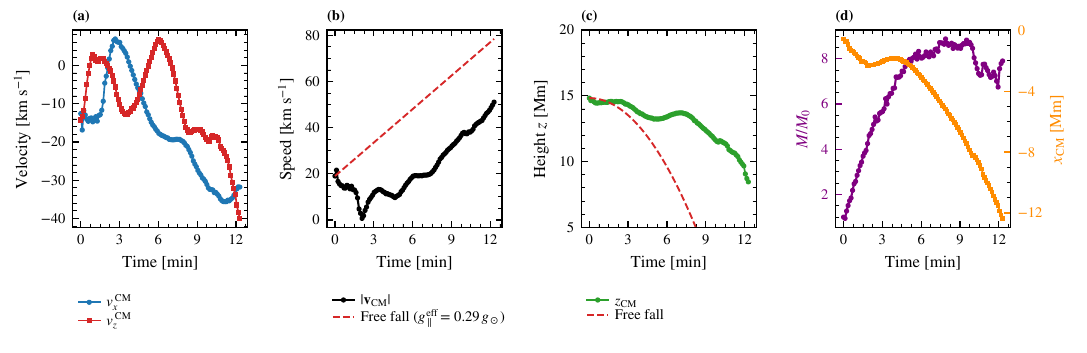}
   \caption{Evolution of the first tracked blob ($t=11\,735$--$12\,472$~s). (a) centre-of-mass velocity components. (b) total speed (black) versus the free-fall prediction for $g_\parallel^\mathrm{eff}\approx0.3\,g_\odot$ (dashed). (c) height $z_\mathrm{cm}(t)$ versus a free-fall parabola. (d) normalised mass $M/M_0$ and horizontal position $x_\mathrm{cm}$.}
   \label{fig:velocity}
\end{figure*}

Both condensations fall sub-ballistically. Figure~\ref{fig:velocity} shows the first blob: after forming at $z\approx8$~Mm it is carried briefly upward by the persisting evaporation upflow while it accretes (its mass grows from $\sim\!1$ to $\sim\!9\,M_0$), then descends with its total speed remaining well below the free-fall curve for the relevant $g_\parallel^\mathrm{eff}\approx0.3\,g_\odot$, reaching $\sim\!60$~km~s$^{-1}$ only in the final drainage. Across both blobs the maximum speeds, $\sim\!50$--$60$~km~s$^{-1}$, are only $\sim\!30$--$60\%$ of the corresponding free-fall values, within the observed $30$--$150$~km~s$^{-1}$ range \citep{AntolinRouppe2012}. Two braking mechanisms operate together. The thermal-pressure gradient builds a cushion ahead of the descending blob, as in 1D models \citep{Muller2003, Antolin2010}; in addition, where the field line is locally horizontal within the dip ($b_z=0$), the projected gravity $g_\parallel$ changes sign and pushes plasma back towards the dip minimum, trapping it. The dynamic acceleration from the integrated force budget tracks the kinematic acceleration obtained by differencing the centre-of-mass velocity, confirming that this decomposition accounts for the motion seen in the simulation.

This dual character (magnetic support across the field, hydrodynamic balance along it) was implicitly assumed in 1D loop models with rigid geometry \citep{Muller2003, Muller2005, Antolin2010}. It is not guaranteed a priori once the field can deform in response to the condensation weight and to the strong pressure depletion of catastrophic cooling \citep{Fang2015, Xia2017}; the present simulation shows that, even with a freely evolving geometry, the parallel dynamics remain essentially hydrodynamic while the field supplies the transverse support.
\begin{table}
   \caption{Properties of the two tracked condensations.}
   \label{tab:blobs}
   \centering
   \begin{tabular}{l c c}
   \hline\hline
    & Blob 1 & Blob 2 \\
   \hline
   Time interval [s]               & 11\,735--12\,472 & 23\,657--24\,819 \\
   Fall duration [min]             & $\sim$14 & $\sim$20 \\
   $z_\mathrm{cm}^\mathrm{init}$ [Mm] & $\sim$15 & $\sim$16 \\
   $v_\mathrm{max}$ [km\,s$^{-1}$] & $\sim$60 & $\sim$50 \\
   $g_\parallel^\mathrm{eff}/g_\odot$ & $\sim$0.3 & $\sim$0.4 \\
   Peak $M/M_0$                    & $\sim$9 & $\sim$12 \\
   Median $|F_{L,\parallel}|/|F_{g,\parallel}|$ & $\approx$0.5\% & $\approx$0.5\% \\
   \hline
   \end{tabular}
\end{table}

\subsection{Seismology of coronal rain oscillations}
\label{sec:seismology}

As the condensations settle into their magnetic dips they oscillate transversely, and the period of this motion can be used for magnetoseismology: the inference of the local magnetic field and Alfv\'en speed, otherwise inaccessible in the corona, from the observed wave properties \citep{Roberts1984}. We first derive the dispersion relation of the relevant mode (Sect.~\ref{sec:kinktheory}), then measure the period and invert it for the mode length (Sect.~\ref{sec:kinkobs}), and finally test that inversion against the dip geometry through a multi-model comparison (Sect.~\ref{sec:multimodel}).

\subsubsection{Analytical framework: kink mode in a mass-loaded flux tube}
\label{sec:kinktheory}
Consider a dense condensation ($\rho_i$) embedded in the corona ($\rho_e$), threaded by a field $\mathbf{B}$, with density contrast $\chi=\rho_i/\rho_e\gg1$. Assuming field continuity across the interface ($B_i\approx B_e$), the internal and external Alfv\'en speeds are related by
\begin{equation}
   v_{Ai} = \frac{B}{\sqrt{4\pi\rho_i}} = \frac{v_{Ae}}{\sqrt{\chi}},\qquad
   v_{Ae} = \frac{B}{\sqrt{4\pi\rho_e}}.
   \label{eq:alfven}
\end{equation}
A transverse displacement of the tube axis is a kink ($m=1$) perturbation \citep{Edwin1983}. 
Its phase speed in the long-wavelength (thin-tube, $ka \ll 1$) limit is the kink speed
\begin{equation}
    c_k = \left(\frac{\rho_i v_{Ai}^2 + \rho_e v_{Ae}^2}{\rho_i + \rho_e}\right)^{1/2}=v_{Ae}\sqrt{\frac{2}{1+\chi}},
\label{eq:ck}
\end{equation}
where the second equality follows from $B_i \approx B_e$ (Eq.~\ref{eq:alfven}). The factor of two arises from the added-mass effect: a cylinder of radius $a$ oscillating transversely entrains an external inertia $\pi a^2\rho_e$ per unit length. 
In the limit $\chi\gg1$ this gives $c_k\simeq v_{Ai}\sqrt2$. For a slab \citep{Edwin1982} the inertial coupling instead depends on the product $kx_0$ (wavenumber times half-width): in the slender-slab limit $kx_0\ll1$ the external medium dominates and the kink phase speed tends to $v_{Ae}$, while for $kx_0\gg1$ the cylindrical result is recovered.

The parameter that actually governs the inertial regime, however, is neither $\chi$ nor $kx_0$ alone but their product, the mass-loading parameter
\begin{equation}
   \mathcal{M} \equiv \chi\,k\,x_0,
   \label{eq:massload}
\end{equation}
which compares the blob mass per wavelength ($\propto\rho_i x_0$) with the external mass displaced by the oscillation ($\propto\rho_e/k$). When $\mathcal{M}\gg1$ the blob inertia dominates regardless of geometric slenderness: the rarefied external medium contributes negligibly even if $kx_0<1$. In this regime the dynamics reduce to a loaded string, a flux rope of tension $B^2/4\pi$ and line density $\rho_i$, whose phase speed is simply the internal Alfv\'en speed, $c_\mathrm{eff}=v_{Ai}=v_{Ae}/\sqrt\chi$. Note that this is the  result in the cylindrical framework without the $\sqrt2$ added-mass factor, which the string limit correctly drops.

If the condensation is confined to a dip of length $L$, with the steep density gradients at its edges acting as nodes, the fundamental standing mode has period
\begin{equation}
   P = \frac{2L}{c_\mathrm{eff}} = \frac{2L\sqrt\chi}{v_{Ae}},
   \label{eq:period}
\end{equation}
which inverts to a seismological estimate of the field-line length participating in the oscillation,
\begin{equation}
   L_\mathrm{eff} = \frac{P\,v_{Ae}}{2\sqrt\chi}.
   \label{eq:leff}
\end{equation}
Because the restoring tension scales as $B^2/(4\pi R_c)$, with $R_c$ the local radius of curvature of the dip, we expect $L_\mathrm{eff}$ to track $R_c$ if the mode is genuinely a local, tension-restored kink.

\subsubsection{Local kink oscillations: period and seismological inversion}
\label{sec:kinkobs}
\begin{figure}
   \centering
   \includegraphics[width=\columnwidth]{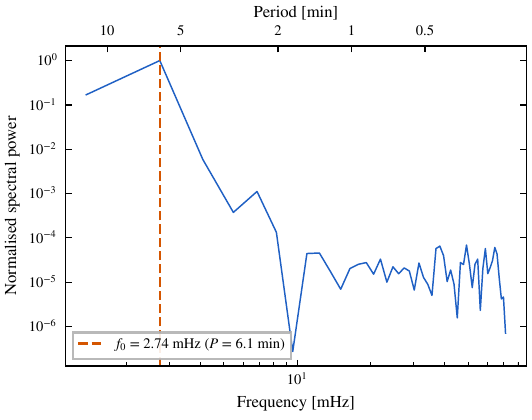}
   \caption{Log-log FFT power spectrum of the detrended centre-of-mass height $z_\mathrm{cm}(t)$ of the second blob. The dominant peak corresponds to a period $P\approx365$~s ($\approx6.1$~min).}
   \label{fig:fft}
\end{figure}

The second condensation shows this behaviour clearly. Its centre-of-mass height $z_\mathrm{cm}(t)$ does not decrease monotonically but undergoes several bounces of amplitude $\sim\!1$--$2$~Mm superimposed on the descent, with corresponding reversals of $v_z$ of $\sim\!10$--$20$~km~s$^{-1}$. The motion is predominantly transverse to the local field, excluding a longitudinal (acoustic) interpretation. An FFT of the detrended signal yields a dominant period $P\approx365$~s ($\approx6.1$~min, Fig.~\ref{fig:fft}), consistent with the peak-to-peak estimate $P=(360\pm30)$~s.

Before adopting the kink interpretation we test it against gravity. \citet{LunaKarpen2012} modelled the large-amplitude longitudinal oscillations of prominence threads as a gravity-driven pendulum of period $P_\mathrm{pend}=2\pi\sqrt{R_c/g}$, set by the curvature radius $R_c$ of the dip. Applied to our dip as a gravity-only baseline this gives $P_\mathrm{pend}\approx850$~s, more than twice the observed value; gravity alone is thus too slow, and accounts for only $\sim\!18\%$ of the restoring force ($\omega_g^2/\omega_\mathrm{obs}^2\approx0.18$). Since our oscillation is transverse rather than longitudinal, this identifies the field, rather than gravity, as the dominant restoring agent. From the simulation we measure, during the oscillation phase, $\chi=24.8$, $v_{Ae}=141.4$~km~s$^{-1}$, and a transverse half-width $x_0=0.73$~Mm; the external corona is sampled beyond the blob's thermal halo to avoid contamination. The internal Alfv\'en speed measured directly, $v_{Ai}=B/\sqrt{4\pi\rho_i}=28.5$~km~s$^{-1}$, agrees well with the indirect value $v_{Ae}/\sqrt\chi=28.4$~km~s$^{-1}$, thus confirming field continuity across the interface (Eq.~\ref{eq:alfven}). Inserting these into Eq.~\eqref{eq:leff}, we obtain a field line length:
\begin{equation}
   L_\mathrm{eff} = \frac{P\,v_{Ae}}{2\sqrt\chi}
     = \frac{365\times141.4}{2\sqrt{24.8}}~\mathrm{km} \approx 5.2~\mathrm{Mm}.
   \label{eq:leffnum}
\end{equation}

\subsubsection{Multi-model comparison}
\label{sec:multimodel}

We now compare $L_\mathrm{eff}$ with the geometry of the dip, measured independently. We measure the radius of curvature of the deformed field line at the dip minima, evaluated at the instants of maximum downward displacement, as $R_c\approx5.03$~Mm, so that $L_\mathrm{eff}/R_c\approx1.04$. To guard against circularity ($L_\mathrm{eff}$ in Eq.~\eqref{eq:leffnum} assumes a wave model), we also form the model-independent speed $2R_c/P=27.5$~km~s$^{-1}$, which the oscillation must have if $L_\mathrm{eff}=R_c$. This matches the directly measured internal Alfv\'en speed $v_{Ai}=28.5$~km~s$^{-1}$ (to within $3.5\%$), thus confirming without assuming a model that the internal Alfv\'en speed sets the oscillation.

Table~\ref{tab:multimodel} extends the comparison to the three wave models of Sect.~\ref{sec:kinktheory}. Only the string model reproduces $L_\mathrm{eff}\approx R_c$. The cylindrical kink overestimates it by a factor $\sqrt2$ (since $c_k\simeq v_{Ai}\sqrt2$ for $\chi\gg1$), and the slender slab overestimates it 5-fold because its $c\to v_{Ae}$ limit assumes $\mathcal{M}\ll1$. 
That assumption is violated here: with $k=\pi/L_\mathrm{eff}$, the mass-loading parameter is $\mathcal{M}=\chi k x_0\approx11$, so that the external medium contributes only $\sim\!1/\mathcal{M}\approx10\%$ of the effective inertia, a $\sim\!5\%$ correction on the phase speed, comparable to the accuracy of the agreement found above. The blob inertia thus dominates, and the string limit, not the slender slab, is the appropriate one despite the slab geometry of the 2.5D box.

\begin{figure}
   \centering
   \includegraphics[width=\columnwidth]{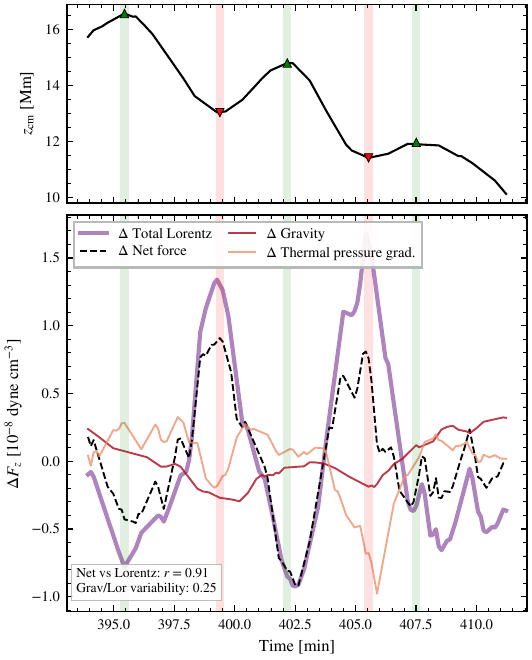}
   \caption{Top: centre-of-mass height $z_\mathrm{cm}(t)$ of the second blob, with maxima (green) and minima (red) marked. Bottom: variations $\Delta F_z$ of the vertical force components about their time averages. The net force (black dashed) tracks the total Lorentz force (purple), $r=0.91$, while gravity (red) and the thermal-pressure gradient (orange) vary little, identifying the Lorentz force as the restoring mechanism.}
   \label{fig:deltaforces}
\end{figure}

The restoring agent is identified directly from the force budget at the oscillation turning points (Fig.~\ref{fig:deltaforces}). The variation of the net vertical force tracks that of the total Lorentz force, with Pearson correlation $r=0.91$, while the gravity and thermal-pressure-gradient variations are comparatively small ($\sigma_\mathrm{grav}/\sigma_\mathrm{Lor}\approx0.25$). The two Lorentz components play complementary roles: at the maxima, where the dip curvature is weakest, magnetic tension acts in its natural downward sense and pulls the blob back; at the minima, where the field beneath the blob is most compressed, the magnetic-pressure gradient pushes it back up. Their combined action, in antiphase with the displacement, produces the harmonic motion; it is already encoded in $v_{Ae}$ in Eq.~\eqref{eq:period}, without any need to separate tension from pressure gradient.

Finally, the inferred mode length, $L_\mathrm{eff}\approx5$~Mm, is far shorter than the loop half-length $L_\mathrm{loop}/2\approx24$~Mm. The oscillation is therefore a local standing kink mode confined to the self-generated dip, decoupled from any global loop mode. The framework also makes a testable prediction: in a fully cylindrical (3D) geometry the added-mass coupling is restored, so the same analysis should yield $L_\mathrm{eff}/R_c\approx\sqrt2$ rather than unity.
\begin{table}
   \caption{Effective oscillation length for three wave models}
   \label{tab:multimodel}
   \centering
   \begin{tabular}{l c c c}
   \hline\hline
   Model & $c$ [km\,s$^{-1}$] & $L_\mathrm{eff}$ [Mm] & $L_\mathrm{eff}/R_c$ \\
   \hline
   String ($c=v_{Ai}$)       & 28.5  & 5.21  & 1.04 \\
   Cylinder ($c=c_k$)        & 39.4  & 7.20  & 1.43 \\
   Slender slab ($c=v_{Ae}$) & 141.4 & 25.84 & 5.14 \\
   Observed ($2R_c/P$)       & 27.5  & 5.03  & 1.00 \\
   \hline
   \end{tabular}
   \tablefoot{The phase speeds are compared with the model-independent estimate $2R_c/P$. Only the string model reproduces $L_\mathrm{eff}\approx R_c$.}
\end{table}

\subsubsection{Global breathing oscillations}
\label{sec:breathing}

Alongside the local kink mode, the loop as a whole undergoes a slow, quasi-periodic vertical expansion and contraction, which we refer to as breathing and measure through the apex height $z_\mathrm{top}(t)$ of the target flux tube. The term is descriptive: to our knowledge no established name exists for this motion, which cannot arise in the one-dimensional loop models in which the TNE cycle is usually studied, where the geometry is fixed by construction. It should not be confused with the sausage ($m=0$) mode, a fast wave that modulates the loop cross-section, nor with the vertically polarised kink mode excited by condensations in a loop of fixed shape \citep{VerwichteKohutova2017, KohutovaVerwichte2017b}, nor with the loop contraction that follows flare energy release. Breathing is a quasi-static geometric response: the field adjusts to the changing plasma pressure over times far longer than any loop transit time, so no standing mode is involved.

\begin{figure}
   \centering
   \includegraphics[width=\columnwidth]{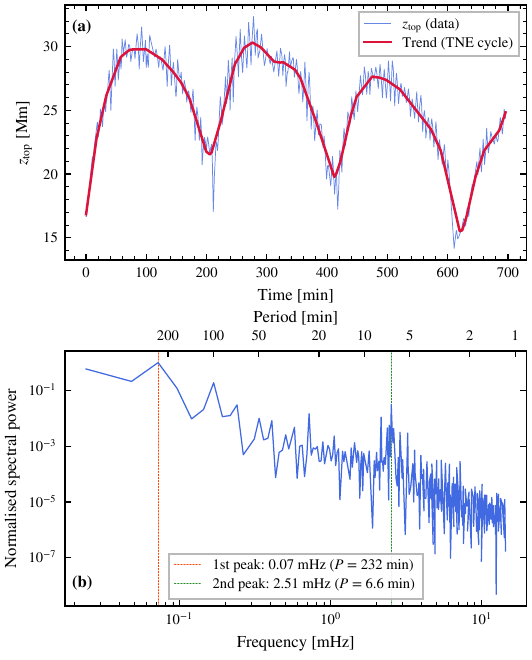}
   \caption{Loop breathing. Top: apex height $z_\mathrm{top}(t)$ (blue) with its low-frequency TNE trend (red), showing the inflation ($\approx\!70$~min) and slower deflation ($\approx\!130$--$145$~min) of each cycle. Bottom: log-log FFT, with the TNE peak at $\sim\!0.07$~mHz ($P\approx232$~min) and a heating-driven peak near $2.5$~mHz ($P\approx7$~min).}
   \label{fig:breathing}
\end{figure}

The apex height $z_\mathrm{top}(t)$ (Fig.~\ref{fig:breathing}) superposes a slow, asymmetric, quasi-periodic trend of period $P_\mathrm{TNE}\approx232$~min on faster fluctuations of $\sim\!1$--$2$~Mm. The slow component is the geometric imprint of the TNE cycle, with $z_\mathrm{top}$ varying between $\sim\!15$ and $\sim\!30$~Mm: evaporative filling inflates the loop within $\approx\!70$~min (at $\approx\!2$--$3$~km~s$^{-1}$), whereas the deflation is more gradual ($\approx\!130$--$145$~min, at $\approx\!1$--$1.5$~km~s$^{-1}$), as the loop cools radiatively and loses pressure support; the two tracked condensations form towards the end of the first two deflation phases. With $P_\mathrm{TNE}/\tau_\mathrm{sound}\approx30$ (for $\tau_\mathrm{sound}=2L/c_s \approx8$~min), this is a thermodynamic breathing, not a standing acoustic mode; it accords with the EUV-pulsation analysis of \citet{Auchere2016}, who showed that such long-period loop pulsations ($3$--$16$~h, a range that brackets our value) are signatures of random pulse trains rather than of vibrational modes. The fast component (FFT peak near $2.5$~mHz, $P\approx7$~min) is the loop's response to individual nanoflares, each driving a small expansion followed by contraction; its predominantly vertical character is consistent with symmetric inflation of the arcade.

\section{Discussion}
\label{sec:discussion}

Our results describe a two-way coupling between the condensations and the field that confines them: the weight of the rain deforms the field lines, and the deformed field in turn governs how the rain falls and oscillates. We discuss below what this implies for the dynamics of coronal rain (Sect.~\ref{sec:active}) and for its use as a seismological diagnostic (Sect.~\ref{sec:prospects}), and we then set out the limitations that bound these conclusions (Sect.~\ref{sec:caveats}).

\subsection{The magnetic field as an active element in coronal rain dynamics}
\label{sec:active}
The field responds dynamically to the condensation weight in the transverse direction, while along its own direction it acts only as a geometric guide. 
The key result is this clear separation between the two directions: the Lorentz force has no component along the field (Sect.~\ref{sec:parallel}), so the descent along the field is hydrodynamic, while across the field the magnetic-pressure gradient and tension, through dip formation, carry a large fraction of the condensation weight (Sect.~\ref{sec:perp}).
This reconciles the success of 1D models, which reproduce coronal rain thermodynamics with a rigid field, with the expectation that a frozen-in field should react to the condensation weight: each holds along a different direction.

The same coupling explains the long-standing puzzle of sub-ballistic fall, without free parameters. As a condensation grows, its weight deepens the dip; the enhanced sub-blob magnetic-pressure gradient and the reversed in-dip tension brake the descent, and where the dip is locally horizontal the projected gravity itself reverses. The braking therefore strengthens with the same quantity, mass, that would otherwise accelerate the fall, a self-regulating mechanism that limits the velocity without invoking ad hoc drag or anomalous viscosity. The pressure cushion of 1D models \citep{Muller2003, Antolin2010} adds to this magnetic support rather than replacing it.

\subsection{Prospects for coronal rain seismology}
\label{sec:prospects}
The agreement $L_\mathrm{eff}\approx R_c$, corroborated by the model-independent identity $2R_c/P\approx v_{Ai}$, shows that the period of an oscillating condensation is set by the local field geometry and Alfv\'en speed. 
The observed period, $\sim\!6$~min, is easily resolved at the cadence of current EUV imagers. In the mass-loaded regime ($\mathcal{M}\gg1$) the period depends on the condensation alone, $P=2L/v_{Ai}$, and not on the external medium: a measured period, together with the length $L$ of the oscillating segment estimated from the geometry of the dip (e.g. from the curvature of the blob trajectory), yields the internal Alfv\'en speed, and hence the local field strength, $B=v_{Ai}\sqrt{4\pi\rho_i}$, once the condensation density is known, e.g., from EUV absorption \citep[$n\approx2\times10^{10}$--$2.5\times10^{11}$~cm$^{-3}$;][]{Antolin2015}. For the same reason, the period does not constrain the density contrast, which enters only through the condition $\mathcal{M}=\chi kx_0\gg1$ for the string limit to apply, that is, as a lower bound, $\chi\gg(kx_0)^{-1}$. For the observed widths of rain clumps, $2x_0\approx300$~km \citep{AntolinRouppe2012}, and $L\approx5$~Mm, one obtains $kx_0\approx0.1$, so that $\mathcal{M}\gtrsim10$ requires $\chi\gtrsim100$, as expected for cores of $\sim\!10^{11}$~cm$^{-3}$ in a corona of $\lesssim\!10^{9}$~cm$^{-3}$, whose density can be estimated independently from EUV emission measures.

\subsection{Limitations and robustness}
\label{sec:caveats}
Several caveats bound the interpretation, as listed in the following:
a) Resolution. 
At $256\times256$ the cell size ($\sim\!0.3$~Mm) resolves the blob transverse half-width ($x_0\approx0.73$~Mm) only marginally, and the condensation scale is in part set by the LLM broadening (Sect.~\ref{sec:microphysics}); the absolute blob width, and hence the precise value of $\mathcal{M}$, are therefore resolution-dependent. The seismological conclusion is nonetheless robust to this, for two reasons: the $L_\mathrm{eff}\approx R_c$ test and the model-independent identity $2R_c/P\approx v_{Ai}$ do not depend on $x_0$, and the string regime requires only $\mathcal{M}\gg1$, which holds here with the external contribution limited to $\sim\!1/\mathcal{M}\approx10\%$ ($\mathcal{M}\approx11$).
b) Statistics. The seismological analysis rests on the single well-resolved oscillation event (blob~2); a population study across many condensations and field strengths is needed to calibrate the diagnostic and is left to future work. 
c) Dimensionality.
The translational invariance of the 2.5D geometry suppresses fully three-dimensional processes (Rayleigh--Taylor and Kelvin--Helmholtz instabilities at the blob interface, and fragmentation along the invariant direction), so the quantitative periods and velocities may shift in 3D, even if the mechanisms should persist; the predicted $L_\mathrm{eff}/R_c\approx\sqrt2$ in cylindrical geometry is a concrete test. 
d) Field strength and topology. 
The arcade field is weak ($B_0=10$~G, and $B\approx5$~G at the height of the oscillating blob), so the field is comparatively easy to deform; these are favourable conditions for the feedback studied here \citep{Gary2001}. Deformability is not set by the plasma-$\beta$ alone, but also by the ratio of the condensation weight to the magnetic pressure, $\delta=\rho gL/(B^2/8\pi)$, with $L$ the length of the condensation along the field \citep{Zhou2018}. For blob~2 at the dip minima we find $\beta\approx1.6$ inside the condensation ($1.2$--$2.1$ in the surrounding corona) and $\delta\approx1$--$2$: the weight is comparable to the magnetic pressure, as in the prominence threads of \citet{Zhou2018}, and the field deformation is correspondingly large. As an order-of-magnitude estimate from this single simulation, scaling the transverse displacement linearly with $\delta$ from the $1$--$2$~Mm found here, a displacement of at least one AIA pixel ($\approx0.4$~Mm) requires $\delta\gtrsim0.5$, i.e. $B\lesssim5\,{\rm G}\,[(n/10^{11}\,{\rm cm^{-3}})(L/1\,{\rm Mm})]^{1/2}$; in our simulation the field remains the restoring agent at $\beta\approx1$--$2$. Typical active-region rain clumps ($n\sim10^{11}$~cm$^{-3}$, $L\approx0.7$~Mm; \citealt{AntolinRouppe2012}) in fields of $\gtrsim10$~G have $\delta\lesssim0.1$, and their displacements would fall below the AIA pixel size: at AIA resolution the effect should be sought in long condensations or rain showers in weak-field loops. 
Stiffer or stronger fields, or non-potential configurations such as twisted or sheared flux \citep{Parker1988, Reale2016}, would resist deformation, so dip formation may be less pronounced in compact active-region loops, while remaining plausible in large, weak-field arches and prominences. 
e) Boundaries.
The reflective upper boundary sits at $70$~Mm, far above the apex, and the equatorial-symmetric sides reproduce a periodic arcade; neither is expected to contaminate the condensation dynamics, but a wider box would remove any residual influence.

\section{Summary and conclusions}
\label{sec:conclusions}
We have analysed coronal rain forming in a 2.5D MHD simulation of a magnetic arcade. The arcade is heated by a storm of stochastic nanoflares at low altitude, in which the field is free to respond to the weight of the condensations. Our main conclusions are:
\begin{enumerate}
   \item Stochastic footpoint heating drives the loop through the TNE cycle and
   produces condensations similar to observed ones ($T\sim10^4$~K, $n\sim10^{10}$--$10^{11}$~cm$^{-3}$) at variable sites along the loop, with an effective period of $\sim\!4$~h.
   \item The weight of the condensations bends the loaded field lines into
   localised magnetic dips. Perpendicular to the field, the enhanced magnetic-pressure gradient, reinforced by the reversed in-dip tension, sets up a new quasi-static balance that partly supports the plasma.
   \item Fall velocities are sub-ballistic ($\sim\!30$--$60\%$ of free fall). Since the Lorentz force has no component along the field (verified in the simulation to within $\approx\!0.5\%$ of the projected gravity), the descent is hydrodynamic; the braking comes from the thermal-pressure cushion and from the self-deepening magnetic dip, a self-regulating mechanism tied to the condensation mass.
   \item The condensations excite a local standing kink mode within the dip
   ($P\approx365$~s). In the mass-loaded regime ($\mathcal{M}=\chi k x_0\approx11$) the appropriate phase speed is the internal Alfv\'en speed (string limit), and the seismologically inferred length $L_\mathrm{eff}\approx5.2$~Mm matches the independently measured curvature radius $R_c\approx5.0$~Mm. A model-independent check, $2R_c/P\approx v_{Ai}$, confirms this without circularity.
\end{enumerate}
The agreement supports a practical seismology of coronal rain: tracking the oscillations of falling blobs can constrain the internal Alfv\'en speed of the condensations and, combined with independent density estimates, the local field strength.
Natural extensions are fully 3D simulations (which would test the predicted $L_\mathrm{eff}/R_c\approx\sqrt2$ and admit 3D instabilities and fragmentation), forward modelling of EUV and optical emission for direct comparison with SDO/AIA and IRIS, and parameter studies over field strength and topology to calibrate the diagnostic and to map where field deformation is dynamically important.

\begin{acknowledgements}
   This work made use of the HPC system MEUSA, part of the Sistema Computazionale per l'Astrofisica Numerica (SCAN) of INAF--Osservatorio Astronomico di Palermo. G.S. acknowledges the Space It Up! project funded by the Italian Space Agency, ASI, and the Ministry of University and Research, MUR, under contract n. 2024-5-E.0 - CUP n.I53D24000060005. F.R. and P.P. acknowledge support from Italian Ministero dell’Università e della Ricerca. G.C. was supported by contract 4105785828 (MUSE) to the Smithsonian Astrophysical Observatory, by NASA grant 80NSSC21K1684, and by contract 8100002705 (IRIS).
\end{acknowledgements}

\end{document}